\documentclass[11pt]{article}
\usepackage{authblk}

\usepackage[T1]{fontenc}
\usepackage[utf8]{inputenc}
\usepackage[margin=1in]{geometry}
\usepackage{parskip}
\usepackage{graphicx}
\usepackage{amsmath,amssymb}
\usepackage{textcomp}
\usepackage{booktabs}
\usepackage{hyperref}

\usepackage{graphicx}
\usepackage{caption}
\usepackage{float}
\usepackage{caption}
\usepackage{subcaption}
\usepackage{booktabs}
\usepackage{xr-hyper}
\usepackage{siunitx}
\usepackage{titlesec}

\title{Insights into the Interlayer Dzyaloshinskii-Moriya Interaction in Epitaxial Co/Ir/Co/Pt Heterostructures}
\author[1]{E. Oleś}
\author[2]{T. Matthies}
\author[3,4]{L. Rózsa}
\author[2]{E. Vedmedenko}
\author[1]{A. Kwiatkowski}
\author[1]{P. Dróżdż}
\author[1]{M. Ślęzak}
\author[1]{T. Ślęzak}
\author[5]{W. Skowroński}
\author[1]{A. Kozioł-Rachwał}

\date{}

\affil[1]{Faculty of Physics and Applied Computer Science, AGH University of Krakow, Krakow, Poland}
\affil[2]{Department of Physics, University of Hamburg, 20355 Hamburg, Germany}
\affil[3]{Department of Theoretical Solid State Physics, Institute of Solid State Physics and Optics, HUN-REN Wigner Research Centre for Physics, H-1525 Budapest, Hungary}
\affil[4]{Department of Theoretical Physics, Budapest University of Technology and Economics, M\H{u}egyetem rkp. 3, H-1111 Budapest, Hungary}
\affil[5]{Institute of Electronics, AGH University of Krakow, Al. Mickiewicza 30, Krakow 30-059, Poland}

\begin{document}
\renewcommand{\thesection}{\Roman{section}}

\titleformat{\section}
  {\normalfont\Large\bfseries}
  {\thesection.}{1em}{\MakeUppercase}
\maketitle

\renewcommand{\thesubsection}{\Alph{subsection}}

\titleformat{\subsection}
  {\normalfont\large\bfseries}
  {\thesubsection.}{1em}{}

\begin{abstract}
The interlayer Dzyaloshinskii-Moriya interaction (IL-DMI) is the antisymmetric, chiral counterpart of the interlayer exchange coupling which causes an exchange bias of the hysteresis curves relevant for spintronics applications. However, its dependence on spacer thickness remains debated and has been probed mostly in structurally disordered sputtered films to date. Here, we use molecular-beam epitaxy to grow epitaxial Co/Ir/Co/Pt heterostructures
  with a T-shaped magnetized magnetic configuration - a perpendicularly magnetized bottom Co layer coupled to an in-plane top Co layer across a stepped Ir spacer - and probe the IL-DMI over a range of Ir spacer thicknesses within a single, structurally well-defined sample. Spatially resolved magneto-optical Kerr effect measurements reveal a chiral exchange bias for out-of-plane fields - an unidirectional shift of the perpendicular hysteresis loop - that provides direct evidence of the IL-DMI. The measured chiral exchange bias exhibits a damped oscillatory dependence on Ir thickness and reverses sign, revealing a reversal of the direction of the IL-DMI coupling vector. First-principles calculations qualitatively reproduce the oscillatory decay and sign change of the IL-DMI. Atomistic simulations establish that the exchange-bias field is not determined by the IL-DMI alone: antiferromagnetic interlayer exchange enhances the bias, whereas ferromagnetic exchange reduces it relative to the IL-DMI effective field in the parameter regime studied. The measurements further reveal reciprocal biasing of the hysteresis loop for in-plane external field, while the simulations account for the loop shifts and the preferred transversal spin orientation during the reversal. The simulations also show that exchange bias can vanish despite finite IL-DMI when the perpendicular magnetization of the bottom layer reverses during the in-plane field sweep; the transverse response helps distinguish this mechanism from vanishing IL-DMI coupling.
These results clarify both the spacer-thickness dependence of the IL-DMI and the conditions under which chiral exchange bias can serve as its experimental measure, establishing epitaxial heterostructures as a platform for tailoring the interlayer chiral coupling.

\end{abstract}

\section{Introduction}

The interlayer exchange coupling (IEC) - an indirect magnetic interaction between two ferromagnetic layers mediated by conduction electrons 
in a nonmagnetic spacer - is a key mechanism governing multilayer spintronic systems \cite{parkin_oscillations_1990}. 
Research has historically focused on its symmetric Ruderman-Kittel-Kasuya-Yosida (RKKY) form, which favors collinear parallel or antiparallel
 alignment and exhibits an oscillatory dependence on spacer thickness \cite{ruderman1954indirect}. 
 This interaction underpins giant magnetoresistance and has enabled the design of synthetic antiferromagnets \cite{dieny_spin-valve_1991}, 
 thereby laying the foundation for the rapidly developing field of synthetic antiferromagnetic spintronics \cite{tsymbal2001perspectives,duine2018synthetic}.

More recently, an antisymmetric counterpart of the IEC has been predicted, the interlayer Dzyaloshinskii-Moriya interaction (IL-DMI) \cite{xia1997noncollinear,vedmedenko2019interlayer}. 
Like other members of the DMI family, it emerges in systems that combine strong spin-orbit coupling (SOC) with broken inversion symmetry. 
Unlike bulk DMI, which stabilizes helices and skyrmion lattices in noncentrosymmetric crystals \cite{gobel2021beyond,muhlbauer2011skyrmion}, 
or interfacial DMI, which stabilizes chiral domain walls and skyrmions at ferromagnet/heavy-metal (FM/HM) interfaces \cite{yu2010realspace,sampaio2013nucleation,ryu2013chiral}, 
the IL-DMI mediates long-range chiral coupling between two ferromagnetic layers separated by a heavy-metal spacer. In FM$_1$/HM/FM$_2$ trilayers, it originates
 from spin-orbit scattering of conduction electrons in the spacer, consistent with the three-site Levy-Fert picture \cite{levy1981anisotropy}. 
 The resulting interaction term $-\mathbf{D}\cdot(\mathbf{M}_1 \times \mathbf{M}_2)$ favors non-collinear alignment of the layer magnetizations, 
 with a chirality set by the coupling vector $\mathbf{D}$. This positions the IL-DMI at the intersection of synthetic antiferromagnetism, spin-orbitronics, and chiral magnetism.

Experimentally, the IL-DMI is most directly revealed through chiral exchange bias. Because the interaction breaks the symmetry of field-driven magnetization reversal 
- favoring one rotational sense of spin alignment over the other - reversal becomes energetically easier along one field direction than along the other, 
producing a unidirectionally shifted hysteresis loop. Following the first confirmations of the predicted interaction \cite{han2019longrange,fernandez2019symmetrybreaking},
 such loop shifts were reported in Co/Pt/Ru/Pt/CoFeB multilayers \cite{fernandez2019symmetrybreaking} and in perpendicularly magnetized Co layers coupled through a Pt/Ru/Pt spacer
  \cite{han2019longrange}, and later extended to TbFe/Co/Pt/Co \cite{avci2021chiral}, D0$_{22}$-Mn$_3$Ga/Pt/Co \cite{zhao2024enhanced}, 
  and Co/Ir/Co multilayers \cite{seki2025antisymmetric}. These studies also established that the IL-DMI is strongly sensitive to the choice of heavy-metal spacer 
  and can be substantially enhanced when the easy axes of the two layers are arranged orthogonally rather than 
  collinearly \cite{avci2021chiral,lin2023critical,zhao2024enhanced}, making chiral exchange bias a robust fingerprint of the interaction.

A central open question concerns how the IL-DMI evolves with spacer thickness. Early experiments suggested a monotonic decrease with increasing 
thickness \cite{avci2021chiral,zhao2024enhanced,zhou2023chiral}, whereas more recent studies reported a damped oscillatory behavior, in closer agreement 
with theoretical expectations \cite{demiroglu2024oscillatory,liang2023rkky,gao2023experimental,lin2024fieldfree}. Resolving this discrepancy is essential 
both for a fundamental description of antisymmetric interlayer exchange and for the development of field-free spintronic 
functionalities \cite{yu2014switching,fukami2016spinorbit,wang2023fieldfree}.

Beyond its thickness dependence, the IL-DMI is also acutely sensitive to the interfacial structure. First-principles calculations revealed that a lateral shift of the 
spacer atoms - the symmetry breaking required to induce the interaction - strongly modifies its strength, and that both the spacer and the magnetic layers contribute
 to the relevant SOC, so that a sizable IL-DMI can arise even with weak-SOC spacers such as Ag \cite{matthies2024interlayer,arregi2023large}. Precisely these 
 structural details are poorly controlled in the sputter-deposited multilayers that have dominated IL-DMI experiments \cite{han2019longrange,fernandez2019symmetrybreaking,avci2021chiral,zhao2024enhanced}, 
 making them structurally ambiguous probes of the underlying physics. Molecular-beam epitaxy (MBE) overcomes this limitation by offering precise control over layer 
 thickness, crystallographic ordering, and interface quality, so that the dependence of the IL-DMI on spacer thickness and interface structure can be disentangled 
 from the uncontrolled disorder of sputter-grown films \cite{herman1996molecular}.

In the present work, we employ MBE to grow epitaxial Co/Ir/Co/Pt heterostructures with a T-shaped magnetic configuration, 
in which a perpendicularly magnetized bottom Co layer is coupled through a stepped Ir spacer to an in-plane magnetized top Co layer.
We probe the IL-DMI over a broad range of spacer thicknesses within a single, structurally well-defined sample, 
thereby moving beyond the sputtered multilayers that have dominated previous experimental studies~\cite{han2019longrange,fernandez2019symmetrybreaking,avci2021chiral,zhao2024enhanced,zhao2025interlayer,Grochot2024}. Using spatially resolved magneto-optical Kerr effect measurements, we observe chiral exchange bias - a unidirectional shift of the perpendicular hysteresis loop - providing direct evidence of the IL-DMI in this epitaxial system. Mapping the exchange-bias field across the Ir thickness steps reveals a damped oscillatory dependence on spacer thickness accompanied by a reversal of its sign, demonstrating that the IL-DMI vector $\mathbf{D}$ itself changes direction as the Ir thickness increases. These experimental observations are complemented by a theoretical analysis, which reproduces the oscillatory, sign-changing character of the coupling and clarifies the dependence of the chiral exchange bias on the IL-DMI, IEC and the magnetic anisotropy. Finally, exploiting the reciprocity of the interaction, we show that the same coupling biases the magnetization reversal of the in-plane top Co layer and selects a preferred chirality of its rotation, in agreement with atomistic spin dynamics simulations.

\section{Results and Discussion}

\begin{figure}[H]
    \centering
    \includegraphics[width=0.6\linewidth]{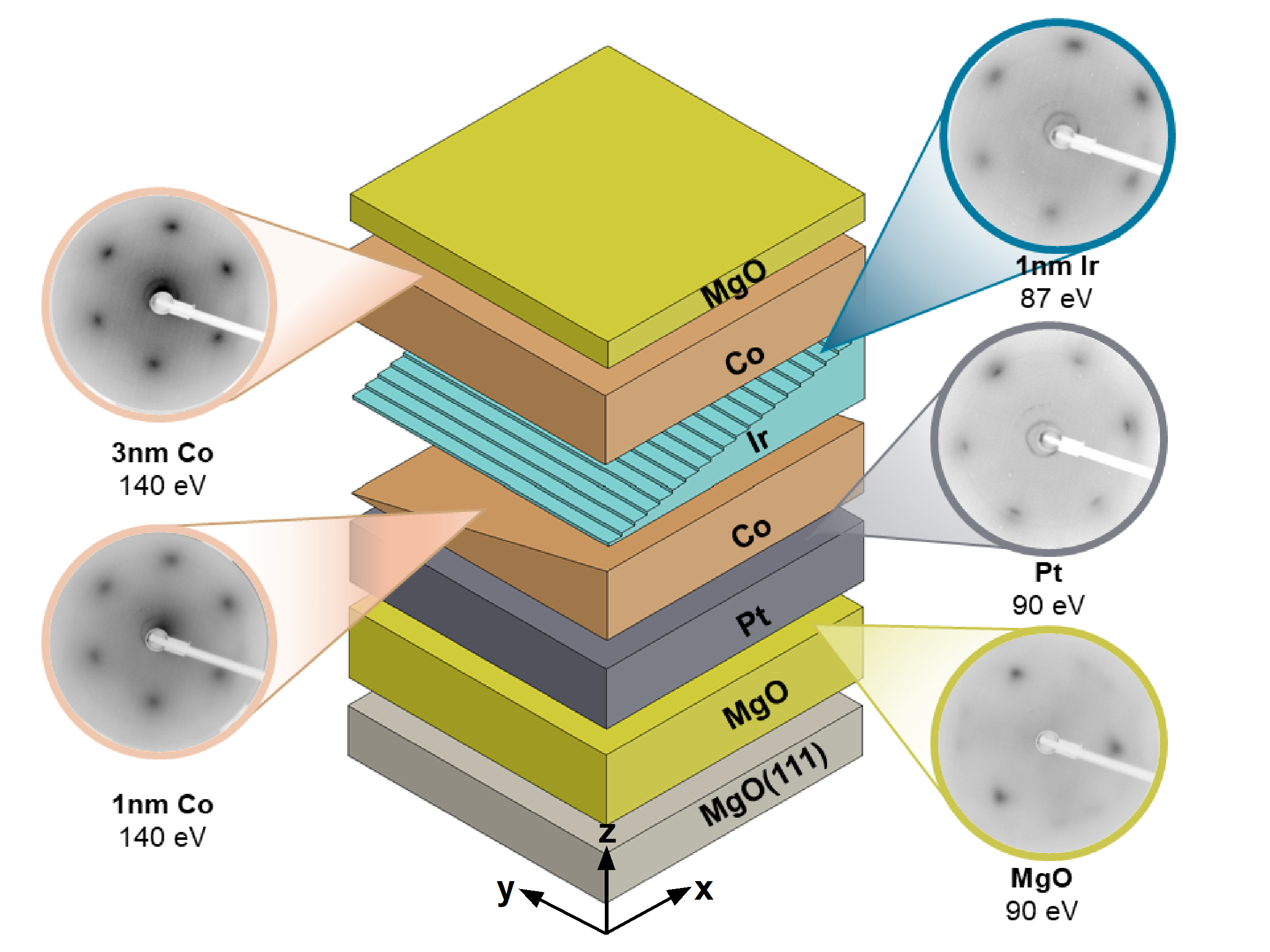}
    \caption{ Schematic illustration of the studied heterostructure. The bottom Co thickness changes from 0 to 2 nm, whereas the thickness of the top Co layer is fixed at 3 nm, and the Ir thickness changes in a step-like manner between 0.15 and 3 nm. Representative LEED diffraction patterns collected after each deposition step are shown alongside.}
    \label{fig:Fig1}

\end{figure}

The studied heterostructure is an epitaxial Co/Ir/Co/Pt stack grown by MBE on MgO(111), shown schematically in Fig.~\ref{fig:Fig1}.
A bottom wedge-shaped and a top Co layer of uniform thickness are separated by a stepped Ir spacer.
The Co thickness wedge and the discrete Ir thickness steps allows the IL-DMI to be probed over a broad range of both thicknesses within a single, structurally well-defined sample. 
Low-energy electron diffraction (LEED) patterns recorded after each deposition step confirm the epitaxial growth and high crystalline quality of all layers (Fig.~\ref{fig:Fig1}). 
Detailed growth parameters are provided in the Methods section (Sec.~\ref{sec:sample}).

\subsection{Magnetic anisotropy of Co layers}
\begin{figure}[H]
    \centering
    \includegraphics[width=0.6\linewidth]{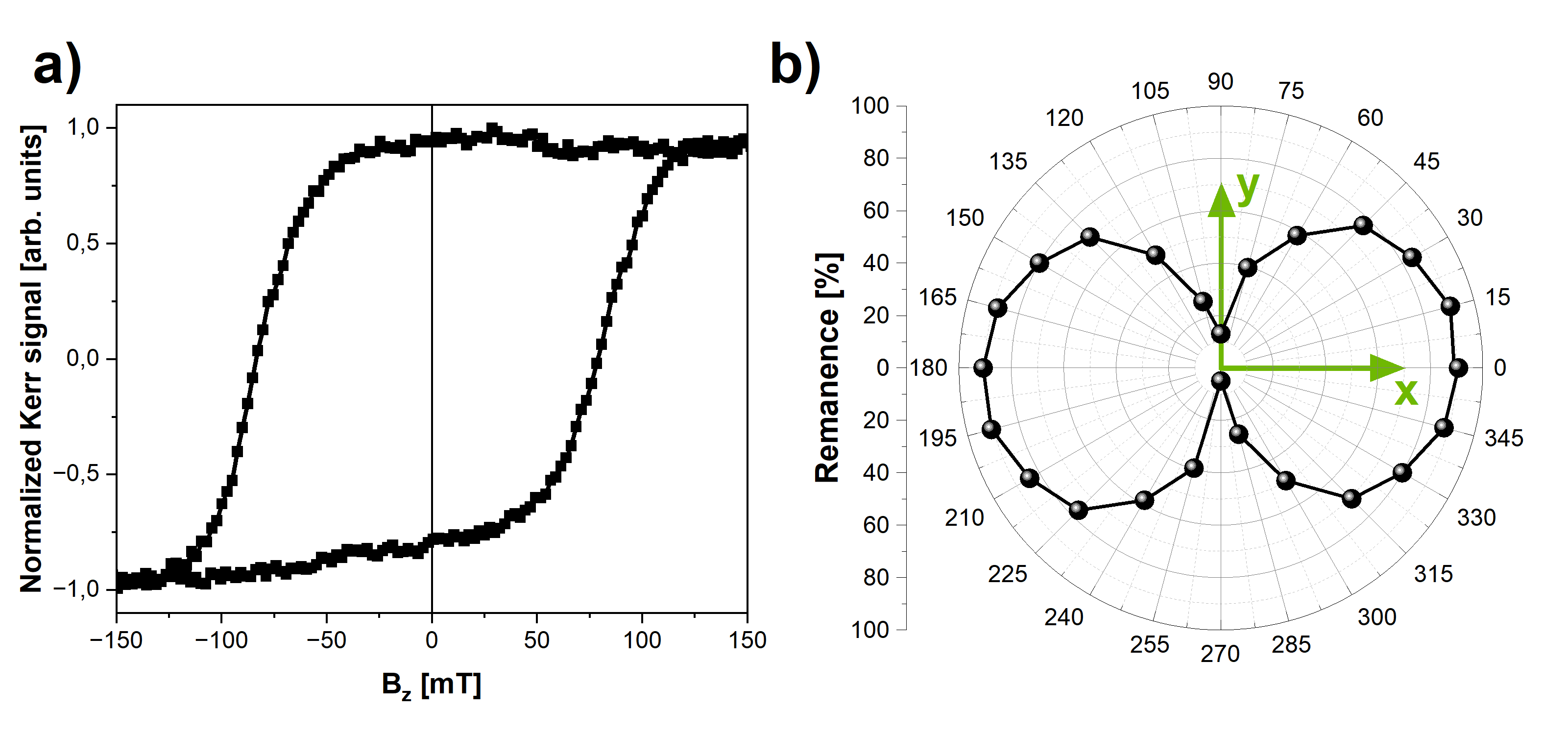}
    \caption{(a) Representative PMOKE loop and (b) angular dependence of the LMOKE remanence measured for the Co/Ir(0.75nm)/Co(0.9nm)/Pt heterostructure.}
    \label{fig:Fig2}
\end{figure}

We first determined the direction of the easy magnetization axis of each Co layer from magnetic hysteresis loops recorded with a magneto-optical Kerr
 effect (MOKE) microscope (see the Methods section for experimental details). Because a MOKE signal sums the contributions of both Co layers, 
 we separate them by design: the top Co layer has a fixed thickness of 3~nm, whereas the bottom Co thickness is varied continuously across
  the wedge, so that any feature that changes with the bottom Co thickness can be attributed to the bottom layer. When the external magnetic 
  field is gradually reversed along the out-of-plane direction, we observe the opening of a hysteresis loop in the polar MOKE (PMOKE)
   configuration, which is sensitive to the out-of-plane component of the magnetization (Fig.~\ref{fig:Fig2}(a)). An open out-of-plane hysteresis loop is observed for a thin bottom Co layer, but gradually closes as the layer thickness increases. Because the top Co thickness is fixed at 3~nm, this thickness-dependent behavior of the loop is a clear indication that the 
   easy magnetization axis of the bottom Co layer lies along the out-of-plane direction, i.e., that the layer exhibits 
   perpendicular magnetic anisotropy (PMA). Mapping the loop along the wedge, we find that the bottom Co layer retains PMA up to 
   a thickness of 1.7~nm, above which the spin-reorientation transition of Co on Pt(111) turns its magnetization in-plane 
 (see Fig.~S2 in the Supplemental Materials). To probe the preferred magnetization direction inside the plane for the top Co layer, we switched to the longitudinal MOKE (LMOKE)
  configuration and recorded hysteresis loops for different in-plane directions of the applied field. The remanence - the magnetization 
  that remains once the field is switched off - is largest along one in-plane direction and smallest along the perpendicular direction.
   A large remanence means that the magnetization stays aligned even at zero field, so the direction of maximum remanence marks the easy axis (EA), 
   along which the layer is most easily magnetized. This azimuthal dependence reveals a pronounced uniaxial in-plane magnetic anisotropy in the top Co layer, with a well-defined EA aligned parallel to one edge of the substrate and an orthogonal hard axis (HA) parallel to the other edge, corresponding to the $x$ and $y$ directions defined in Fig.~\ref{fig:Fig1}, respectively. This anisotropy is observed throughout the entire range of bottom Co thicknesses 
   exhibiting PMA (see Fig.~\ref{fig:Fig2}(b) and Fig.~S3 in the Supplemental Materials). Such a strong anisotropy inside the layer is unexpected, since the Co atoms form a triangular lattice as confirmed by LEED measurements in Fig.~\ref{fig:Fig1}, for which the magnetic anisotropy between the $x$ and $y$ directions is expected to be negligible.

To elucidate the origin of the in-plane anisotropy in the top Co layer, we performed a series of control experiments 
(for details, see the Supplemental Materials). First, we confirmed that the in-plane anisotropy is absent in a single in-plane magnetized Co layer in an 
Ir/Co/Pt/MgO(111) reference sample (see Fig.~S4(a) in the Supplemental Materials), indicating that the anisotropy is not associated with 
the Co wedge. Second, we compared the main sample with a second Co/Ir/Co/Pt sample grown on a substrate rotated by 45$^{\circ}$ relative to the fixed 
deposition geometry, so that the Ir thickness gradient of the two samples points along two crystallographic directions
forming an angle of 45$^{\circ}$ between them 
(see Fig.~S4(b) in the Supplemental Materials). In the main sample the Ir gradient is parallel to a substrate edge, and the EA lies along 
this edge; in the rotated sample the Ir gradient and with it the EA forms an angle of 45$^{\circ}$ with the substrate edge. The EA
thus stays locked to the Ir thickness gradient while rotating by 45$^{\circ}$ relative to the crystallographic directions of the substrate,
 showing that the in-plane anisotropy is set by the Ir deposition geometry rather than by the crystallographic orientation of the layers
  or the substrate.
Taken together, these observations point instead to a growth-induced origin. In our MBE setup, the Co flux is incident 
nearly perpendicular to the substrate surface, whereas the Ir flux arrives at a significantly non-normal angle. Such oblique 
deposition of the Ir spacer layer can naturally produce a micro-wedge: a slight, laterally anisotropic thickness modulation, 
whose symmetry axis is defined by the projection of the Ir flux direction onto the substrate plane rather than by any crystallographic 
axis of the film. To elucidate the impact of this possible micro-wedge on the magnetic anisotropy of the top Co layer, we performed 
additional control experiments in which Co(3~nm)/Ir steps/Co(0.9~nm) multilayers with a fixed thickness of the bottom perpendicular Co layer and 
the top Co layer were grown. This anisotropic micro-wedge of the Ir spacer induces a uniaxial in-plane magnetic anisotropy in the top 
Co layer subsequently grown on top of it, with the easy axis set by the micro-wedge direction. This picture also explains the rotated-substrate
 experiment: the Ir flux is fixed in the laboratory frame, so its projection onto the substrate and hence the micro-wedge and 
 the EA does not move in the laboratory frame when the substrate is rotated. The easy axis is therefore rotated by 45$^{\circ}$ 
 with respect to the crystallographic axes of the substrate while remaining unchanged in the laboratory frame, confirming that the Ir deposition 
 geometry rather than the underlying crystal symmetry governs the in-plane anisotropy of the top Co layer. The uniaxial in-plane anisotropy 
 of the top Co layer established here favors the observation of chiral exchange bias in the bottom Co layer, as it fixes the direction of the 
 in-plane magnetization in the top layer and hence of the IL-DMI effective field acting on the bottom layer, 
 producing an unidirectional shift of its perpendicular hysteresis loop \cite{fernandez2019symmetrybreaking,cascales2023rings}. Such a well-defined direction could also be imposed 
 by an applied in-plane field~\cite{avci2021chiral}.

\subsection{Chiral exchange bias in the bottom Co layer}
\begin{figure}[H]
    \centering
    \includegraphics[width=0.6\linewidth]{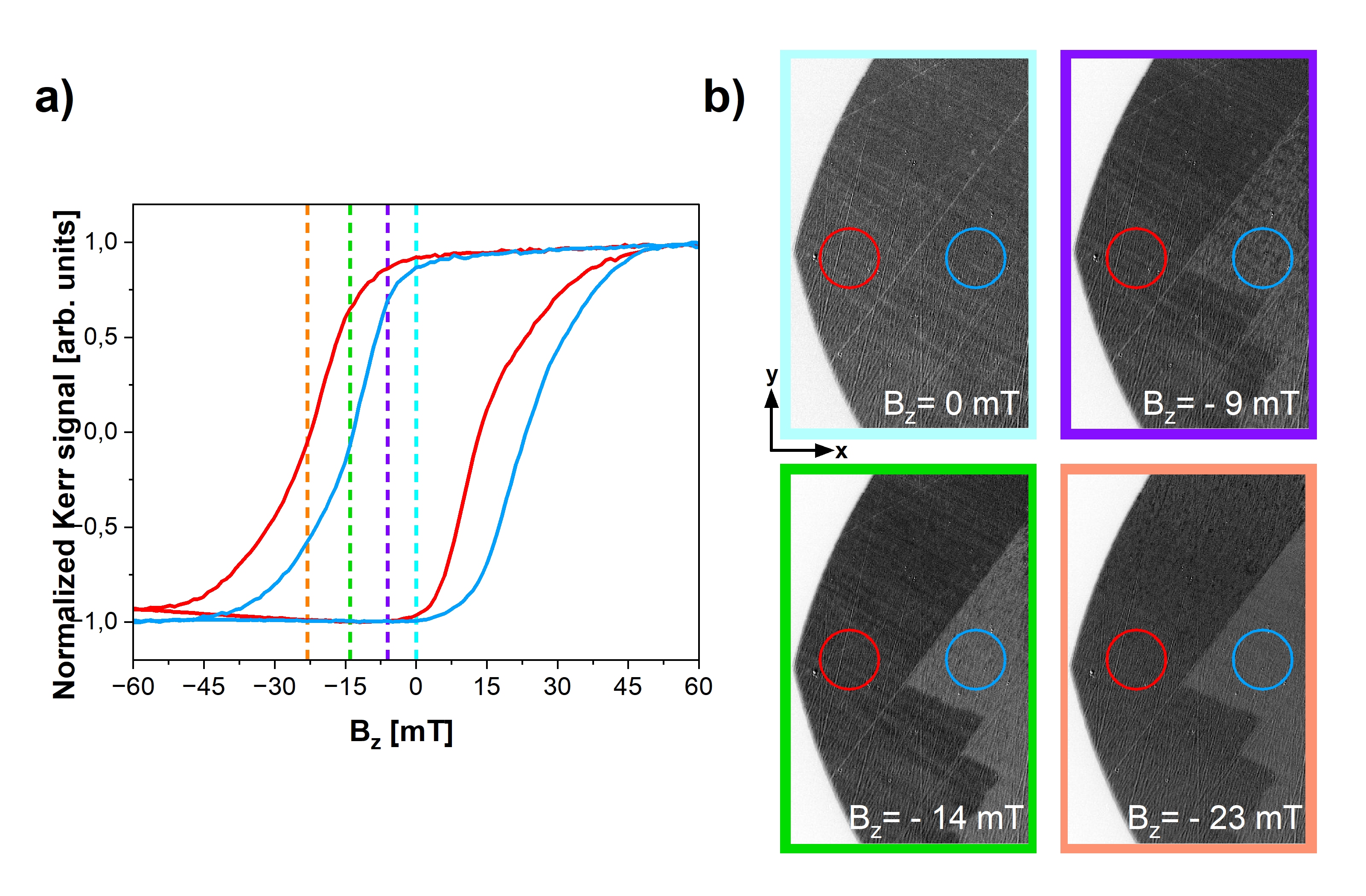}
    \caption{(a) PMOKE hysteresis loops of the bottom Co layer recorded after saturating the top Co layer along its two opposite 
    in-plane directions (red and blue loops); these saturated-state measurements are the data shown here. Within the experimental 
    resolution they coincide with the loops extracted from the two areas hosting opposite in-plane domains marked by the red and blue
     circles in panel (b); the vertical lines mark the fields at which PMOKE microscopy images were acquired.
    (b) PMOKE microscopy images of the Co/Ir(0.6~nm)/Co(1.7~nm)/Pt heterostructure showing successive stages of the magnetization reversal 
    of the bottom Co layer, acquired at the out-of-plane fields marked in panel (a).}
    \label{fig:Fig3}
\end{figure}

Figure~\ref{fig:Fig3}(a) shows PMOKE hysteresis loops collected in the Co/Ir(0.6~nm)/Co(1.7~nm)/Pt
heterostructure after saturation of the top Co layer along its two opposite directions parallel to the in-plane EA (blue and red hysteresis loops).
 Both loops exhibit a clear shift along the field axis, with shifts of opposite sign for opposite magnetizations of the top layer.
 Such a unidirectional loop shift is the hallmark of chiral exchange bias, which can be explained based on the IL-DMI.
When the magnetizations of the two layers are treated as macrospins $\mathbf{M}_1$ and $\mathbf{M}_2$, the Dzyaloshinskii-Moriya interaction has the form $-\mathbf{D}\cdot(\mathbf{M}_1\times\mathbf{M}_2)$. The component of the Dzyaloshinskii-Moriya
 vector perpendicular to the magnetizations in both layers creates an effective field of $|\mathbf{M}_{1}|^{-1}|\mathbf{M}_{2}|^{-1}\mathbf{M}_2\times\mathbf{D}$ in the bottom layer with $\mathbf{M}_1$, 
 which points along the out-of-plane direction. This field is added to the external field and thus introduces a bias in the hysteresis loop. 
 The bias is opposite for the two opposite in-plane orientations of magnetization of the top Co layer as the effective field changes direction accordingly.

The same pair of oppositely shifted loops can also be reproduced locally, within adjacent regions of the sample, by exploiting the 
top-layer domain structure rather than global saturation. To this end, the top Co layer was demagnetized by an oscillating in-plane 
field of decreasing amplitude, which nucleated two antiparallel in-plane domains along the EA, and the PMOKE loops sensitive to the bottom Co layer magnetization were then recorded separately in each domain. The loops obtained in the two antiparallel domains closely match those measured after 
saturating the top Co layer into its two opposite in-plane single-domain states, confirming that the sign of the chiral exchange bias is 
or by domain nucleation.
This local reversal can be followed directly by PMOKE microscopy. Figure~\ref{fig:Fig3}(b) shows images collected at successive stages of 
the magnetization reversal within the region hosting the two in-plane antiparallel domains. As the amplitude of the negative out-of-plane field increases, 
magnetic contrast emerges and evolves, reflecting the reversal of the bottom Co layer's magnetization under the chiral exchange bias. 
The black and white areas correspond to regions of opposite out-of-plane magnetization in the bottom Co layer; through the IL-DMI, however, 
they mirror the in-plane domain pattern of the top Co layer.

To establish the quantitative connection between the magnetic interaction parameters and the chiral exchange bias, we performed atomistic spin dynamics simulations of the hysteresis loops; see Methods for the simulation details. We modeled the system as two triangular atomic layers, with the spins strongly coupled ferromagnetically inside the layers by a nearest-neighbor intralayer exchange interaction $J^{\textrm{IF}}=\SI{20}{meV}$. Motivated by the experimental observations, we set the preferred magnetization direction in the top Co layer by choosing an easy-axis on-site anisotropy in the plane $K^{\rm top}_x=\SI{0.5}{\micro eV}$, with the $x$ axis corresponding to the direction of the Ir step growth, and a hard-axis on-site anisotropy $K_z^{\rm top}=\SI{-10}{\micro eV}$ perpendicular to the $xy$ plane. In the bottom layer, we set an out-of-plane easy axis using the anisotropy value of $K^{\rm bot}_z=\SI{3}{\micro eV}$. These effective anisotropy values represent magnetocrystalline and demagnetization effects for different Co layer thicknesses in the top and bottom layers, as well as the observed anisotropy in the plane connected to the Ir step growth direction. The two layers are coupled through the IEC $J^{\textrm{IL}}$ and the IL-DMI vector $\mathbf{D}$, considered between pairs of atoms directly above each other in the two-layer structure, the values of which were varied during the simulations.

\begin{figure}[H]
    \centering
    \includegraphics[width=0.6\linewidth]{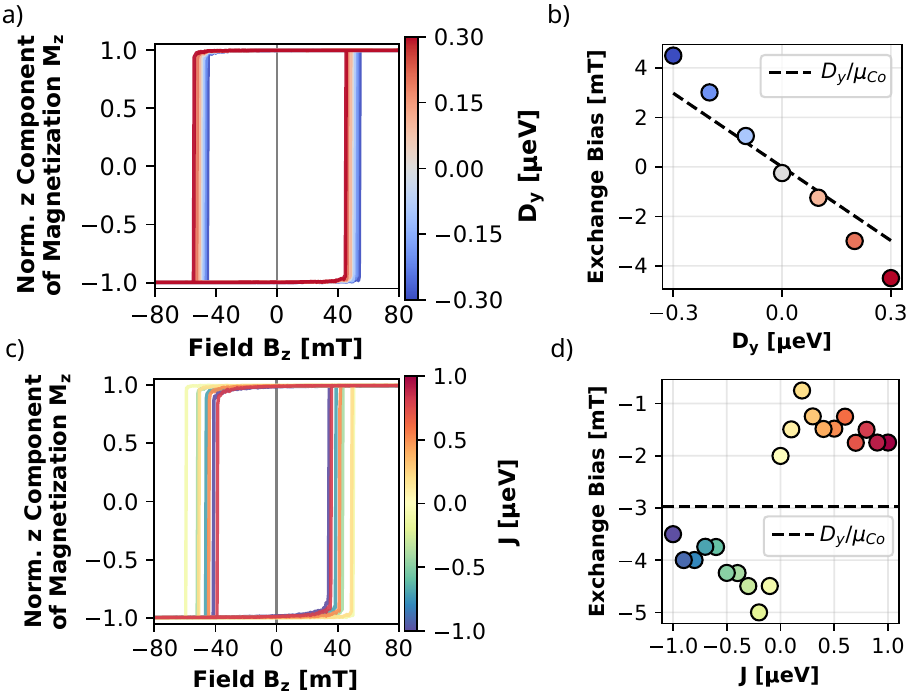}
    \caption{Simulated PMOKE signal for different interlayer interactions. Dependence of the exchange bias on (b) the IL-DMI and (d) the IEC. PMOKE signal, identified with the $z$ magnetization component in the bottom layer normalized to the saturation magnetization of the bottom layer, for varying values of (a) the IL-DMI and (c) the IEC, with the same color coding as in panels (b) and (d), respectively. The fixed interaction values are $J^{\textrm{IL}}=\SI{-0.3}{\micro eV}$ in panels (a) and (b) and $D_{y}=\SI{0.3}{\micro eV}$ in panels (c) and (d). Dashed lines in panels (b) and (d) show the value of the IL-DMI effective field $B_{D}=D_{y}/\mu_{\textrm{Co}}$ on the bottom layer when the top layer is magnetized along the positive $x$ direction.}
    \label{fig:Fig4}
\end{figure}

We simulated hysteresis loops by applying an external magnetic field along the out-of-plane direction, and changing its value from one saturation direction to the opposite one, then reversing the field again. Results of these simulations are shown in Fig.~\ref{fig:Fig4}. The out-of-plane magnetization component of the whole system calculated from the simulations is identified with the PMOKE signal in the hysteresis curves. The interlayer interactions were kept weaker than the anisotropy terms in both layers, which ensured that the magnetizations of the two layers remained close to perpendicular to each other throughout the simulations, with the top layer close to the positive $x$ direction and the bottom layer oriented along $+z$ or $-z$ depending on the field direction. In Fig.~\ref{fig:Fig4}(a), the hysteresis curves for various values of the IL-DMI are shown. It can be observed that the IL-DMI primarily influences the exchange-bias field $B_\mathrm{EB}=(|B_1|-|B_2|)/2$, defined as the shift of the loop center away from zero field, where $|B_1|$ and $|B_2|$ are the absolute values of 
two field values at which the bottom Co layer reverses on the descending and ascending branches of the loop. The IL-DMI has less effect on the shape or the width of the hysteresis curves. The extracted values of $B_\mathrm{EB}$ are displayed in Fig.~\ref{fig:Fig4}(b), and show good qualitative agreement with the value of the IL-DMI field $B_{D}=D_{y}/\mu_{\textrm{Co}}$ calculated for two perpendicularly magnetized layers from the macrospin model, denoted by a dashed line. Surprisingly, it is found that the value of the exchange-bias field $B_\mathrm{EB}$ may even surpass that of the IL-DMI field $B_{D}$. To analyze this effect further, we also performed simulations for different values of the IEC, shown in Fig.~\ref{fig:Fig4}(c). We found that the IEC primarily influences the width of the hysteresis curve, it becoming wider for lower absolute values of the IEC. The width and shape of the hysteresis is also influenced by the values of the anisotropy parameters, and the parameter regime was chosen such that the simulated hysteresis curve approximates the experimentally observed curve for $d_\mathrm{Ir} = 1.5$~nm shown in Fig.~\ref{fig:Fig5}(d) below. A closer inspection of the simulations reveals that the hysteresis curves are not identical for positive and negative values of the IEC with the same magnitude. This is better visible in Fig.~\ref{fig:Fig4}(d) showing the extracted exchange-bias fields. Apparently, the exchange-bias field is enhanced for antiferromagnetic coupling $J^{\textrm{IL}}<0$ and reduced for ferromagnetic coupling $J^{\textrm{IL}}>0$. This can be qualitatively understood in the following picture: The switching from the negative to the positive magnetization happens approximately at the field value where the external field compensates the contributions from the anisotropy, IL-DMI and IEC fields: $B_{1}=B_{K}+B_{D}+B_{J}(B_{1})$. Here, the IEC field only stems from the magnetization of the top layer along the out-of-plane direction induced by the field, $B_{J}(B_{1})=-J^{\textrm{IL}}\delta B_{1}$, where $\delta B_{1}$ is the $z$ component of the tilted magnetization and $\delta>0$ is determined by the strength of the anisotropies. The dependence of $B_{K}$ and $B_{D}$ on $B_{1}$ may be neglected in this approximation, since they are present without this tilting. Along the opposite direction, the switching happens approximately at $B_{2}=-B_{K}+B_{D}+B_{J}(B_{2})$, where the anisotropy field is reversed, the IL-DMI field keeps its orientation, and the IEC field is also reversed because $B_{2}$ has an opposite sign. Rearranging these equations results in $B_\mathrm{EB}=B_{D}/\left(1+J^{\textrm{IL}}\delta\right)$, predicting an enhancement of the exchange-bias field for $J^{\textrm{IL}}<0$ and a decrease for $J^{\textrm{IL}}>0$. Overall, these simulations show that the IL-DMI is necessary for the chiral exchange bias and determines its sign. The IL-DMI field $B_{D}$ provides a useful estimate of the exchange-bias
   field $B_\mathrm{EB}$, although the latter is also affected by other interactions.

\subsection{Spacer thickness dependence of the exchange bias}
\begin{figure}[H]
    \centering
    \includegraphics[width=1\linewidth]{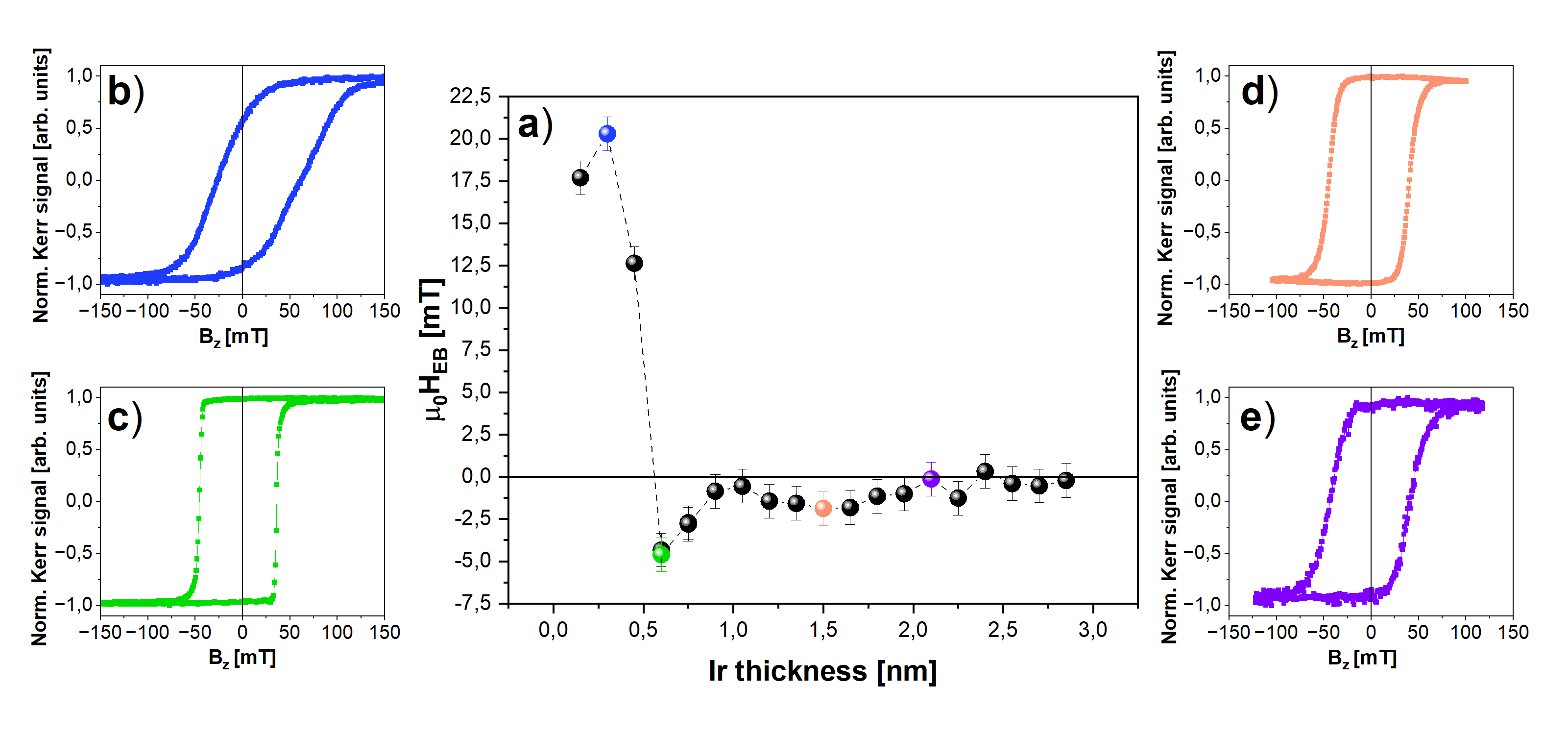}
    \caption{(a) Exchange bias dependence on Ir thickness determined from PMOKE hysteresis loops for a fixed Co thickness of 1.4 nm. Panels (b-e) represents normalized PMOKE loops measured for selected Ir thicknesses marked by the corresponding colored points.}
    \label{fig:Fig5}
\end{figure}

To systematically investigate the dependence of the 
exchange bias on Ir spacer thickness, we collected PMOKE hysteresis loops 
across the Ir thickness gradient at a fixed bottom Co thickness. Prior to the PMOKE measurements, the top Co layer was saturated into a single-domain state by applying a saturating in-plane magnetic field along the EA direction, ensuring a well-defined magnetization state of the top Co layer. From each loop we extracted the exchange-bias field $B_\mathrm{EB}$ defined above. The resulting $B_\mathrm{EB}$ as a function of Ir spacer thickness, measured at a Co thickness of 1.4~nm, is plotted in Fig.~\ref{fig:Fig5}(a). The data reveal a damped oscillatory dependence: for $d_\mathrm{Ir} \leq 0.5$~nm, $B_\mathrm{EB}$ is positive, reaching a maximum of $B_\mathrm{EB}=+20$~mT at $d_\mathrm{Ir} \approx 0.3$~nm. $B_\mathrm{EB}$  
 then changes sign and becomes negative, with a minimum of $B_\mathrm{EB}=-5$~mT at $d_\mathrm{Ir} \approx 0.6$~nm, indicating a reversal of the IL-DMI effective-field direction. Further oscillations in 
$B_\mathrm{EB}$ persist with increasing Ir thickness, until the exchange bias becomes negligible for $d_\mathrm{Ir} \geq 2.3$~nm. A change of sign in $B_\mathrm{EB}$ is accompanied by a change of shape of hysteresis loops which become less square-like for $d_\mathrm{Ir} \leq 0.5$~nm. Based on the atomistic simulations above, we conclude that the sign change of $B_\mathrm{EB}$ indicates that the IL-DMI coupling vector $\mathbf{D}$ itself reverses direction as the Ir spacer thickness increases.

The observed damped oscillatory behavior stands in marked contrast with the monotonic, exponentially decaying dependence of the 
exchange bias on spacer thickness reported in earlier sputter-deposited systems~\cite{avci2021chiral,zhao2024enhanced,zhou2023chiral}, 
and is instead in good qualitative agreement with the RKKY-like picture predicted for the IL-DMI theoretically~\cite{demiroglu2024oscillatory} and with recent experimental reports in sputtered multilayers that likewise found an oscillatory modulation of the 
exchange-bias strength with spacer thickness~\cite{liang2023rkky,gao2023experimental,lin2024fieldfree}. Crucially, however, those studies observed only a variation in the magnitude of the exchange bias 
without a sign change, whereas our data show an unambiguous reversal of the sign of $B_\mathrm{EB}$.

\begin{figure}[H]
    \centering
    \includegraphics[width=0.6\linewidth]{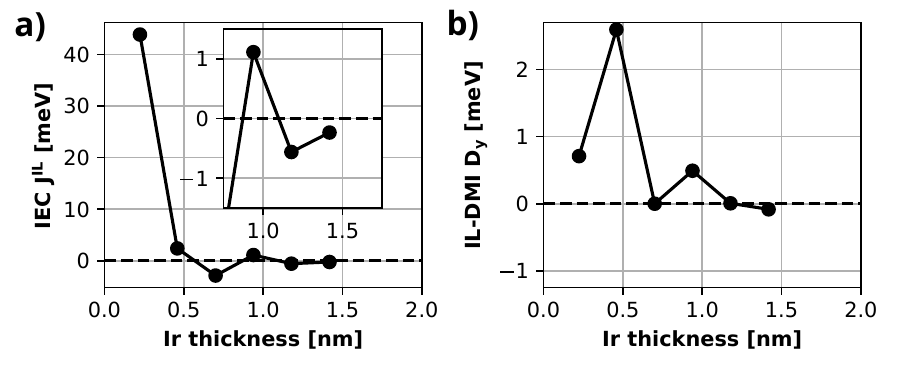}
    \caption{(a) IEC and (b) IL-DMI values determined from first-principles calculations for different Ir thicknesses. 
    Positive values of $J^{\rm IL}$ in panel (a) indicate a ferromagnetic coupling. The inset shows a zoomed-in view of the oscillations at higher thicknesses.
    }
    \label{fig:Fig6}
\end{figure}

The change in the sign of the IL-DMI and therefore of the chiral exchange bias with spacer thickness can be qualitatively reproduced by density-functional theory (DFT) calculations shown in 
Fig.~\ref{fig:Fig6}. The computational details are given in the Methods section.
The calculations are performed for a single atomic layer of Co and varying numbers of atomic layers of Ir on the top of bulk hcp Co. Modelling the full wedge geometry in DFT was computationally not feasible. To model the symmetry breaking introduced by the
stepped growth of the Ir layer, we shifted the atoms in the lowest Ir atomic layer from the hcp stacking to the bridge position,
which results in a finite effective IL-DMI in a macrospin model. This procedure has also been applied in previous DFT works on the IL-DMI~\cite{han2019longrange,matthies2024interlayer}. We find that both the IEC in Fig.~\ref{fig:Fig6}(a) and the IL-DMI in Fig.~\ref{fig:Fig6}(b) show an oscillatory decay with the Ir layer thickness.

Note that the values of the IEC and the IL-DMI obtained from the first-principles calculations in Fig.~\ref{fig:Fig6} are considerably higher in magnitude than the values used in the atomistic simulations in Fig.~\ref{fig:Fig4}. Similar discrepancies may be observed between the interactions from first-principles simulations and model calculations in earlier works~\cite{han2019longrange}. This discrepancy is partly explained by the fact that the precise experimental geometry with the step growth of Ir cannot be included in the first-principles simulations, which effects the value of the IL-DMI in particular. Furthermore, in the experiments both the top and bottom Co layers consist of multiple atomic layers, and taking multiple atomic layers into account may strongly influence the value of the exchange-bias field, as shown in earlier works~\cite{Yanes2018}. For these reasons, the atomistic model used in the simulations may only be considered an effective model mapped to two interacting atomic layers, where the interaction parameters do not correspond to actual interatomic exchange or Dzyaloshinskii-Moriya interactions. Conversely, this effective model does not require fitting a high number of interaction parameters which are strongly influenced by the precise atomic positions in the layered structure, while it still describes the phenomena primarily influencing the hysteresis curves.

\subsection{Effect of IL-DMI on the magnetization reversal in the top Co layer}

The chiral exchange bias presented above demonstrates that the in-plane magnetized top Co layer exerts an
IL-DMI effective field on the perpendicularly magnetized bottom Co layer, shifting its magnetization reversal.
Owing to the reciprocal nature of the interaction, the same coupling must act in reverse: the
perpendicularly magnetized bottom Co layer should likewise exert an effective in-plane field on the top Co layer. 
To probe this reciprocal effect directly, we first saturated the bottom Co layer into 
a well-defined perpendicular state using an out-of-plane field of 300~mT. We then recorded hysteresis loops of the in-plane magnetization component parallel to the applied field,
 which is dominated by the top Co layer, and, in a separate measurement, of the component transverse to the field (see Chapter 1 of the Supplemental Materials for details).
Figure~\ref{fig:Fig7} compares these hysteresis loops for two regions of the same sample that differ in Ir spacer thickness: one
at $d_\mathrm{Ir} = 1.5$~nm (Fig.~\ref{fig:Fig7}(a, c)), where a pronounced chiral exchange bias is observed
in PMOKE (cf. Fig.~\ref{fig:Fig5}(d)), and one at $d_\mathrm{Ir} = 2.1$~nm (Fig.~\ref{fig:Fig7}(b, d)), where the 
exchange bias vanishes (cf. Fig.~\ref{fig:Fig5}(e)).
The former thickness was chosen for two reasons: besides its pronounced chiral exchange bias, its PMOKE loop is rectangular. This 
shape indicates that the bottom Co layer switches sharply between fully saturated perpendicular states, so that over 
the small in-plane field range used to reverse the top Co layer the bottom layer does not deviate appreciably from its out-of-plane direction.
\begin{figure}[H]
    \centering
    \includegraphics[width=1\linewidth]{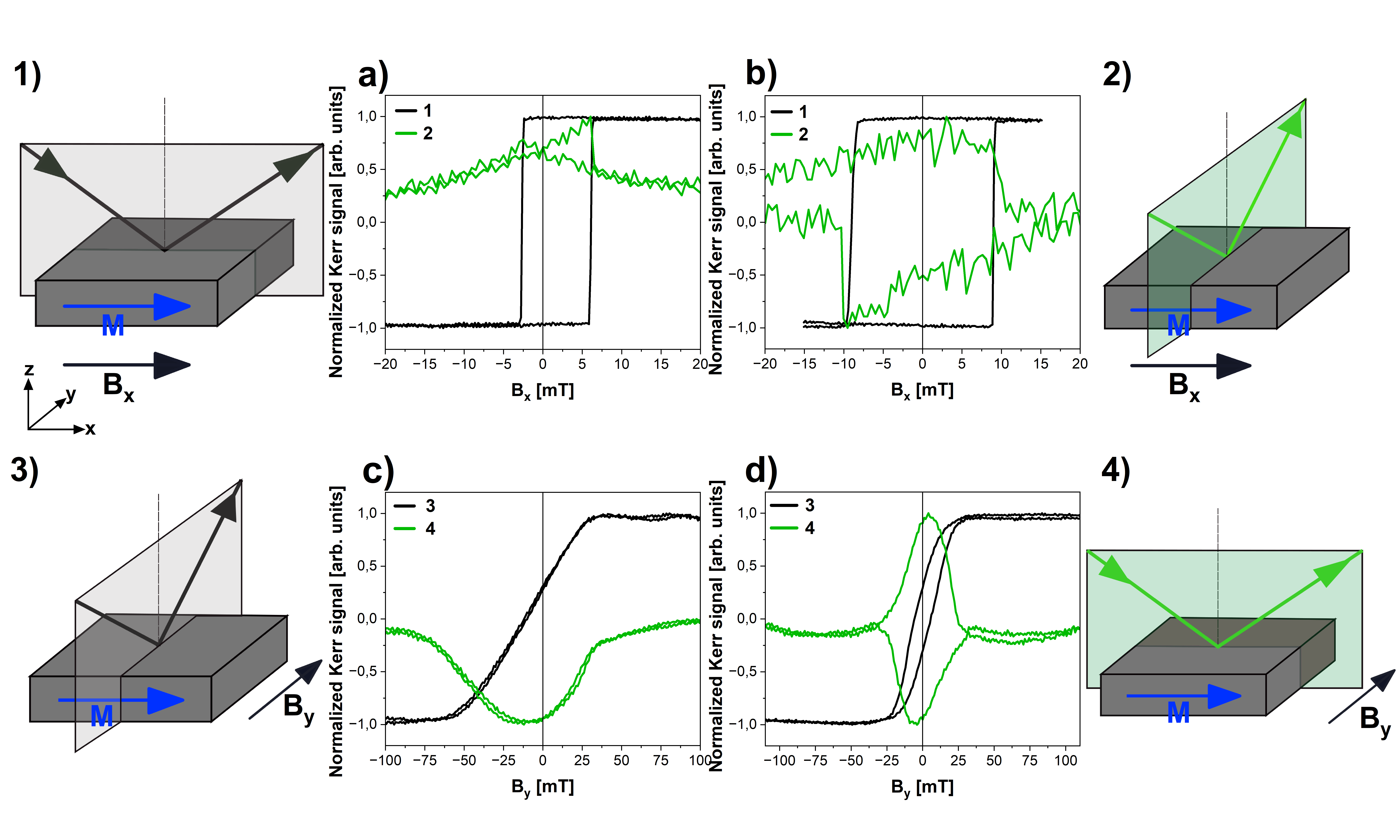}
    \caption{Hysteresis loops of the top Co layer measured after saturating the bottom Co(0.9nm) layer into a single-domain perpendicularly magnetized state. 
    Insets (1)--(4) illustrate the geometry of each MOKE measurement: the direction of the external magnetic field and the plane of the incident light relative to the remanent magnetization.
     (a),(b)~Loops recorded with the field applied along 
    the EA and sensitivity to the magnetization component parallel to the EA (black) and to the HA (green), for $d_\mathrm{Ir} = 1.5$~nm (a)
     and $d_\mathrm{Ir} = 2.1$~nm (b). (c), (d)~Loops recorded with the field applied along the HA and sensitivity to the magnetization component 
     parallel to the HA (black) and to the EA (green), for $d_\mathrm{Ir} = 1.5$~nm (c) and $d_\mathrm{Ir} = 2.1$~nm (d). Blue arrows indicate
      the magnetization direction in the remanent state.}
    \label{fig:Fig7}
\end{figure}

\begin{figure}[H]
    \centering
    \includegraphics[width=1.0\linewidth]{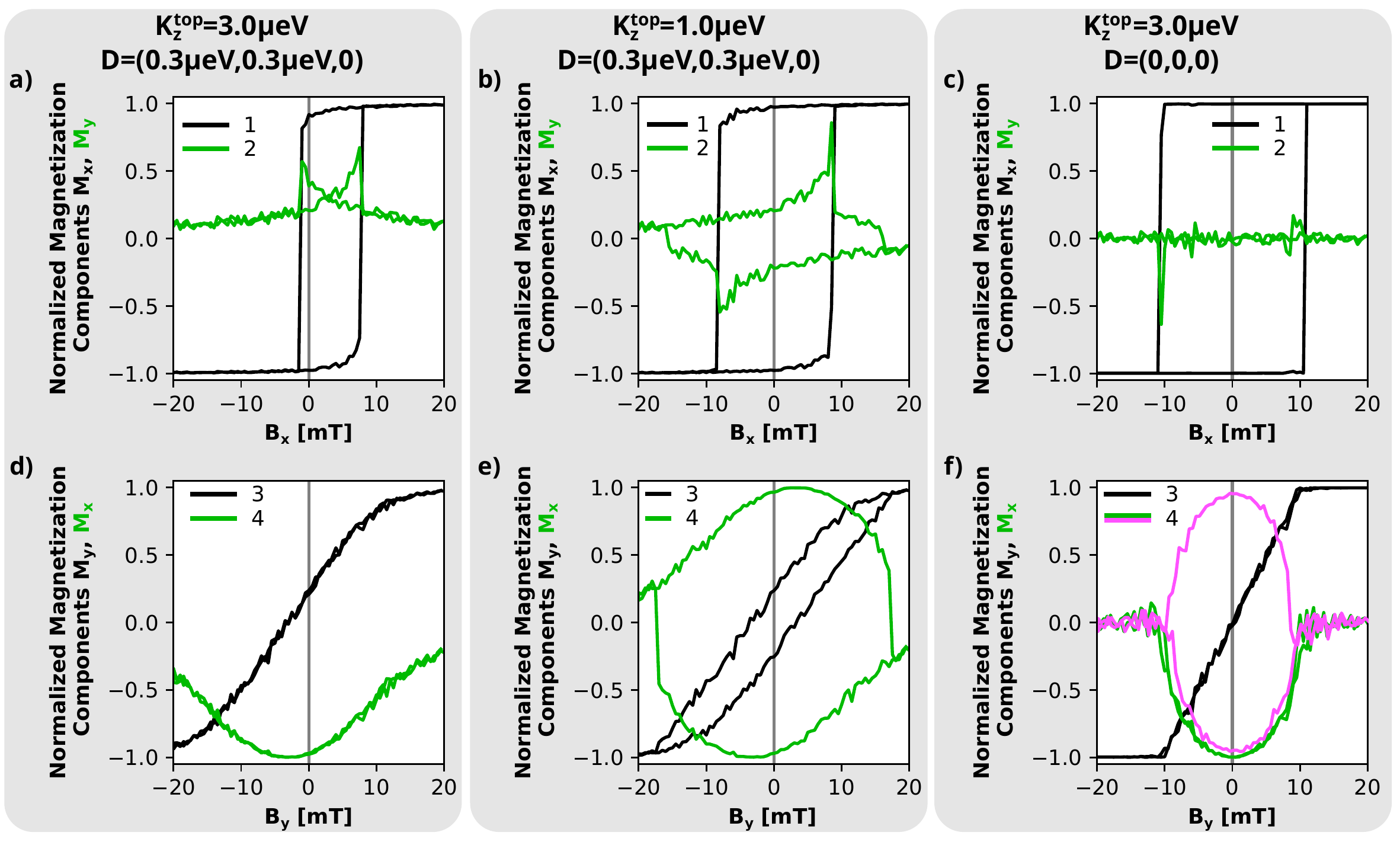}
    \caption{Simulated hysteresis loops in the field geometries shown in Fig.~\ref{fig:Fig7}. The black curve is the sum over the magnetic moments projected onto the direction of the external field in the top layer. The green curve is the sum over the in-plane components perpendicular to the field. 
    Each curve is normalized by dividing with the saturation magnetization of the top layer. In panels (a), (b), and (c), the field points along the direction of the easy axis $x$. In panels (d), (e) and (f), the field points along the hard axis $y$. In panels (a), (c), (d), and (f), the bottom layer has an easy-axis anisotropy of $K_z^ {\rm bot}=\SI{3}{\micro eV}$,
    while in panels (b) and (e), the anisotropy in the bottom layer is reduced to $K_z^ {\rm bot}=\SI{1}{\micro eV}$. 
    The labels 1, 2, 3 and 4 in the legend refer to the four geometries in Fig.~\ref{fig:Fig7}. The green and pink curves in panel (f) 
    show TMOKE signals for two different runs.}
    \label{fig:Fig8}
\end{figure}

To interpret these loops, we use the macrospin model of the layers where the 
IL-DMI can be written as 
$E_{\mathrm{IL\text{-}DMI}}=-\mathbf{D}\cdot(\mathbf{M}_{\mathrm{IP}}\times\mathbf{M}_{\mathrm{OOP}})$, 
where $\mathbf{M}_{\mathrm{IP}}$ and $\mathbf{M}_{\mathrm{OOP}}$ denote the magnetization vectors of the 
in-plane and out-of-plane magnetized Co layers, respectively. For a fixed perpendicular magnetization of the bottom Co layer, 
the interaction acts on the top in-plane magnetized Co layer as an effective field: $\mathbf{B}_{D}\propto-\mathbf{D}\times\mathbf{M}_{\mathrm{OOP}}$.
 Defining the easy and hard axes as $x$ and $y$, respectively, an in-plane DMI vector $\mathbf{D}=(D_x,D_y,0)$ 
 generates $\mathbf{B}_{D}\propto(-D_y,D_x,0)$: a shift of the easy-axis loop therefore reflects 
an effective-field component along the easy axis, associated with $D_y$, whereas a shift of the hard-axis loop 
reflects a hard-axis component associated with $D_x$. To understand the shape of the 
measured loops, we compare each of them with
atomistic spin dynamics simulations of the two coupled layers in Fig.~\ref{fig:Fig8}.
 The effective spin model is the same as for the out-of-plane hysteresis loops in Fig.~\ref{fig:Fig4}, and we identify the Kerr signal with the calculated different magnetization components of the whole system normalized between -1 and 1.
 
We first consider the $d_\mathrm{Ir} = 1.5$~nm region, 
where chiral EB was observed in the PMOKE loop. 
With the field along the EA
 the hysteresis loop in the magnetization component along the field axis is clearly asymmetric around zero field
 (geometry~1; Fig.~\ref{fig:Fig7}(a), black), 
a direct manifestation of the IL-DMI effective field biasing the reversal of the top Co layer and mirroring the chiral exchange bias found for the bottom layer. 
The transverse signal recorded in the same field geometry (geometry~2; Fig.~\ref{fig:Fig7}(a), green) is markedly asymmetric: instead of the symmetric
 butterfly response of a uniaxial ferromagnet,
 in which two peaks of opposite sign and comparable magnitude reflect the two equivalent reversal branches, the dominant peak is accompanied 
 by a much weaker feature of the same sign.
  The atomistic simulation for this geometry, using $J^{\rm IL}=-\SI{0.3}{\micro eV}$ and $D_{x}=D_y=\SI{0.3}{\micro eV}$ and the other parameters from Fig.~\ref{fig:Fig4}, is shown in Fig.~\ref{fig:Fig8}(a). The simulations reproduce the exchange bias in the component along the field direction and the two peaks of the same sign in the transverse component.
 The exchange bias may be explained by the presence of the IL-DMI similarly to Fig.~\ref{fig:Fig4}, with the difference that the magnetization of the top layer is reversed here while the bottom layer remains almost exactly parallel to the $z$ axis. In the transverse magnetization component, the $D_{x}$ component of the IL-DMI prefers the same sign for the $M_{y}$ component for the same orientation of the bottom layer for both directions of the field sweep, explaining the observation of two peaks with the same sign. 

Applying the field along the hard axis probes the same region of the sample
in a complementary geometry. The loop probing the magnetization
 component parallel to the field (geometry~3; Fig.~\ref{fig:Fig7}(c), black) is likewise shifted with respect to zero field, revealing the hard-axis component 
 of the effective field associated with $D_x$, while the easy-axis-sensitive measurement (geometry~4; Fig.~\ref{fig:Fig7}(c), green) shows a single pronounced
 peak instead of the symmetric peak-and-valley of an unbiased rotation, confirming that one rotational pathway is energetically preferred by the $y$ component of the IL-DMI. 
 The corresponding simulation in Fig.~\ref{fig:Fig8}(d) reproduces this response.
 These features originate from the IL-DMI, as was confirmed by reversing the perpendicular magnetization of the bottom Co layer, 
 which reverses both the sign of the easy-axis loop shift and the sign of the dominant transverse peak (Fig.~S5 in the Supplemental Materials);
  the asymmetric transverse response was reproduced over several independent reversals, establishing it as a robust feature. Together with the out-of-plane hysteresis loop shown in Fig.~\ref{fig:Fig4}(a), the effective model using the interlayer parameters $J^{\rm IL}=-\SI{0.3}{\micro eV}$ and $D_{x}=D_y=\SI{0.3}{\micro eV}$ reproduces the experimentally observed hysteresis loops quantitatively well for all magnetic-field orientations and different in-plane spin components.

At $d_\mathrm{Ir} = 2.1$~nm, the behavior is qualitatively different. Neither the easy-axis (Fig.~\ref{fig:Fig7}(b), black) nor the hard-axis 
(Fig.~\ref{fig:Fig7}(d), black) hysteresis loop 
shows exchange bias, and the transverse signals form open loops (Fig.~\ref{fig:Fig7}(b), (d), green) rather than the 
asymmetric and single-peak responses of the $d_\mathrm{Ir} = 1.5$~nm region. A vanishing loop shift could a priori arise from two distinct mechanisms: 
either the IL-DMI itself becomes small at this spacer thickness, following its oscillatory decay (Fig.~\ref{fig:Fig5}), or the bottom Co layer no longer 
remains fixed and reverses during the in-plane sweep, so that the 
effective field from the IL-DMI is reversed together with the direction of the external field. The simulations
distinguish between these two possibilities. 
When the perpendicular anisotropy of the bottom layer is reduced from $K_z^ {\rm bot}=\SI{3}{\micro eV}$ to $K_z^ {\rm bot}=\SI{1}{\micro eV}$ so that its magnetization flips during the loop (Fig.~\ref{fig:Fig8}(b,e)), both the 
vanishing bias and the opening of the transverse loop are reproduced, because reversing $\mathbf{M}_{\mathrm{OOP}}$ simultaneously reverses the IL-DMI 
effective field. Setting $\mathbf{D}=\mathbf{0}$ while keeping the bottom layer fixed (Fig.~\ref{fig:Fig8}(c,f)), in contrast, removes the bias 
and produces no transversal component of the magnetization during the reversal (Fig.~\ref{fig:Fig8}(c), green).
The simulated magnetization component $M_y$ for the field applied along HE is stochastic: the reversal can proceed along either the positive or the 
negative $y$ direction, so that the transverse loop may or may not open from run to run (see the green and purple curves in Fig.~\ref{fig:Fig8}(f)). Since the transverse loops measured at $d_\mathrm{Ir} = 2.1$~nm 
are consistently open, we conclude that the vanishing bias most likely arises because the sign of the out-of-plane ($z$) component of the bottom Co layer
magnetization flips during the hysteresis loop, rather than from a genuinely vanishing IL-DMI.
Taken together, these measurements and 
atomistic simulations demonstrate that the IL-DMI directly influences the magnetization reversal 
of the in-plane magnetized top Co layer. The shifts of both the easy-axis and the hard-axis hysteresis loops of the top layer reveal that the IL-DMI vector 
has non-zero $D_x$ and $D_y$ components, which impose a unidirectional effective field on the top layer and select a preferred chirality of its 
magnetization rotation.

\section{Conclusions}

In summary, we have investigated the IL-DMI interaction in epitaxial Co/Ir/Co/Pt heterostructures grown by MBE, 
in which a perpendicularly magnetized bottom Co layer and an in-plane magnetized top Co layer are coupled across a stepped Ir spacer in a T-shaped magnetic configuration.
 Spatially resolved MOKE measurements reveal a chiral exchange bias providing direct evidence of the IL-DMI in this 
 epitaxial system. Atomistic spin dynamics simulations for an effective model of two atomic layers confirm that the IL-DMI is responsible for the exchange bias, but the value of the exchange bias may differ from the IL-DMI effective field calculated for two perpendicular macrospins, since it is also affected by the sign and the magnitude of the interlayer exchange coupling. Mapping the exchange-bias field across the Ir thickness reveals a damped oscillatory dependence accompanied by a reversal of its sign, demonstrating that 
 the IL-DMI vector $\mathbf{D}$ itself changes direction as the spacer thickness increases. This behavior contrasts with the monotonic decay reported for sputter-deposited 
 multilayers and, unlike earlier studies that observed only a modulation of the IL-DMI magnitude~\cite{liang2023rkky,gao2023experimental,lin2024fieldfree}, provides direct evidence for a sign change of the coupling. 
 Density-functional theory calculations qualitatively reproduce 
 the decay, the oscillation, and the sign change of the IL-DMI with Ir spacer thickness.
 Exploiting the reciprocity of the interaction, we further demonstrated that the same coupling biases the magnetization reversal of the in-plane top Co layer 
and selects a preferred chirality of its rotation, in agreement with atomistic spin dynamics simulations; the shifts of both the easy- and hard-axis hysteresis loops 
show that the IL-DMI vector has non-zero $D_x$ and $D_y$ components. The simulations demonstrated that a vanishing exchange bias is not necessarily an indication for no IL-DMI between the layers, but may also be explained by a simultaneous reversal of the magnetization in both layers during the hysteresis loops. It was shown that analyzing the transversal spin components during the reversal may aid in distinguishing between these two scenarios.

More broadly, these results establish single-crystalline, epitaxial heterostructures 
as a reproducible platform for studying the IL-DMI. They also draw attention to the fact that the chiral exchange bias may differ from the strength of the IL-DMI effective field calculated for two perpendicularly magnetized layers in a macrospin model. These observation offer a route toward 
tailoring the amplitude and chirality of the IL-DMI interaction.
Being able to set the sign and strength of this coupling 
through the spacer thickness is especially relevant for field-free deterministic spin-orbit-torque switching of perpendicular magnets, 
where the built-in chiral coupling can supply the symmetry-breaking in-plane effective field that otherwise has to be provided by an external 
bias magnet~\cite{yu2014switching,fukami2016spinorbit,wang2023fieldfree}, and for deterministically selecting the chirality of domain walls 
and skyrmions in synthetic-antiferromagnetic racetrack and memory devices~\cite{duine2018synthetic,gobel2021beyond}.

\section*{Acknowledgements}
This work was financially supported by the grant no. 2025/59/B/ST3/01503
founded by the National Science Centre, Poland, by the Excellence initiative-research university (IDUB) programme of the AGH University of Krakow, by the National Research, Development, and Innovation Office (NRDI) of Hungary under Project Nos. FK142601 and ADVANCED 149745, as well as by the Hungarian Academy of Sciences via a János Bolyai Research Grant (No. BO/00178/23/11). E.Y.V. and T.M. acknowledge financial support provided by the Deutsche Forschungsgemeinschaft (DFG) via Project No. 514141286. 

\section*{Data availability}
There are no publicly available research data supporting this manuscript. Requests for
further information or data should be sent to the authors.

\section*{APPENDIX A: Methods}
\appendix

\renewcommand{\thesection}{\arabic{section}}

\titleformat{\section}
  {\normalfont\Large\bfseries}
  {\thesection.}{1em}{}

\section{Sample preparation}
\label{sec:sample}
The samples were grown by MBE on one-side polished MgO(111) single-crystalline substrates. After annealing the substrate for 30~min at 870~K, a 5~nm thick homoepitaxial MgO buffer layer was deposited at 720~K to ensure a contamination-free surface \cite{koziol2014antiferromagnetic}. A 7~nm thick Pt seed layer was then deposited at room temperature at a rate of approximately 0.03~nm/min and subsequently annealed at 800~K for 30~min to improve surface quality and promote epitaxial growth of the overlying layers. A wedge-shaped bottom Co film was grown at room temperature with a thickness
ranging from 0 to 2~nm across the 10~mm wide substrate; this range was chosen to span the spin reorientation transition (SRT) of Co on Pt(111)\cite{CoPt}, thereby accessing thicknesses at which the bottom Co layer exhibits perpendicular magnetic anisotropy (PMA). Following Co deposition, Ir spacer strips with lateral dimensions of 0.5~mm~$\times$~10~mm and thicknesses stepped from 0.15~nm to 3~nm in increments of 0.15~nm were deposited using a shutter moved perpendicular to the Co thickness gradient. This two-dimensional wedge geometry enables a systematic investigation of the IL-DMI dependence on both Co and Ir thickness within a single sample. The Ir layers were deposited at room temperature and subsequently annealed at 670~K for 30~min. Finally, a 3~nm thick top Co layer - chosen to be sufficiently thick to ensure in-plane magnetic anisotropy - was deposited at room temperature, and the entire stack was capped with a 3~nm thick MgO overlayer to prevent oxidation. The structural quality and epitaxial growth of all layers were monitored in situ by low-energy electron diffraction (LEED) after each deposition step (Fig.~\ref{fig:Fig1}).

\section{Magneto-optical Kerr effect measurements}
\label{sec:moke}
Magnetic characterization was carried out with a wide-field magneto-optical Kerr effect (MOKE) microscope (Evico Magnetics GmbH) equipped with a white-light LED source, enabling spatially resolved hysteresis loops and magnetic-domain imaging. Depending on the selected LED and its angle of incidence, the microscope was operated in the polar (PMOKE), longitudinal (LMOKE), or transverse (TMOKE) configuration, sensitive to the out-of-plane magnetization and to the in-plane components parallel and perpendicular to the 
external field in the plane, respectively (see Supplemental Materials for details). The perpendicular remanence of the bottom Co layer was mapped along the Co wedge in PMOKE, and the uniaxial in-plane anisotropy of the top Co layer was determined from the azimuthal dependence of LMOKE loops.

\section{\textit{Ab initio} calculations}
\label{sec:DFT}
The magnetic interactions including the IL-DMI were determined for Co/Ir/Co multilayers from first-principles calculations.
Bulk Co was described by 8 atomic layers in hcp stacking. 1-6 atomic layers of Ir were added in fcc stacking on top of the Co layers. A final single Co atomic layer is placed on top of the Ir layers, continuing the fcc stacking. The density functional theory (DFT) program Siesta~\cite{soler2002siesta,garcia2020siesta} was used to find the 
relaxed geometry of the structure. Pseudopotentials were taken from the Pseudo Dojo website~\cite{vansetten2018pseudodojo}. A double-$\zeta$ polarized basis set, a $10\times 10\times1$ $\mathbf{k}$ point grid, and a real-space grid with a mesh cutoff of 1000~Ry were used. 
It is assumed that the in-plane lattice constant in the whole structure corresponds to that of bulk Co ($a=2.49$~\AA), which was obtained by scanning the lattice constant and minimizing the total energy. The interlayer distances were determined with molecular dynamics; the calculations were carried out until all forces were smaller than 0.001~eV/\AA. The bottom 6 Co layers were held fixed in the bulk geometry. The resulting interlayer distances
are shown in Tab.~S1 in the Supplemental Materials. Over all Ir thicknesses, the average distance between the Ir and Co layers is $0.886 a$ and the average distance between two adjacent Ir layers is $0.967 a$.

The relaxed geometry is then used to calculate the magnetic interactions with the screened Korringa–Kohn–Rostoker (SKKR) method~\cite{Szunyogh1994skkr,zabloudil2005skkr}. In the SKKR program, 16 energy points on a semicircle contour in the upper complex semiplane, 546 $\mathbf{k}$ points in the reduced Brillouin zone, and an angular momentum cutoff of $l_{\rm max}=3$ are used.
To get a non-vanishing DMI, 
the 3-fold rotational symmetry of the relaxed geometry had to be broken.
Since directly modeling the wedge geometries from the experiments would require using atomic unit cell sizes well beyond the computational capabilities, this symmetry breaking was achieved instead by laterally shifting the Ir layer closest to the bulk Co layer to the bridge position ($\Delta x=1/(2\sqrt{3}) a$), as was also performed in Refs.~\cite{han2019longrange,matthies2024interlayer}. This shift results in an effective IL-DMI vector along the $y$ direction, because 
the $xz$ mirror plane is preserved.
Interactions were calculated between pairs of atoms up to $5a$ distance in the plane, and between the Co layers above and directly below the Ir layers. 
By summing over all interactions between pairs of Co atoms in the two layers, 
the interactions of an effective macrospin model are obtained, as described in Ref.~\cite{matthies2024interlayer}. Out of these parameters, the IEC and the IL-DMI are shown in Fig.~\ref{fig:Fig6}.

\section{Atomistic spin model}
\label{sec:spinmodel}

To investigate the hysteresis loops, we consider an atomistic magnetic model of two ferromagnetic atomic layers coupled by IEC and IL-DMI in the Vampire software package~\cite{evans2014atomistic}. The spin Hamiltonian is
\begin{align}
    H=&-\frac{1}{2}J^{\text{IF}}\sum_{\langle i,j \rangle}\mathbf{S}_i^{\rm bot}\cdot\mathbf{S}_j^{\rm bot}-\sum _i \left(\mu_{\rm Co} \mathbf{B}\cdot\mathbf{S}_i^{\rm bot}+ K^{\rm bot }_{z}(\mathbf{S}_i^{\rm bot}\cdot\hat{\mathbf{e}}_z)^2\right)\nonumber\\
    &-\frac{1}{2}J^{\text{IF}}\sum_{\langle i,j \rangle}\mathbf{S}_i^{\rm top}\cdot\mathbf{S}_j^{\rm top}- \sum _i \left(\mu_{\rm Co} \mathbf{B}\cdot\mathbf{S}_i^{\rm top}+ K^{\rm top }_{x}(\mathbf{S}_i^{\rm top}\cdot\hat{\mathbf{e}}_x)^2+K^{\rm top }_{z}(\mathbf{S}_i^{\rm top}\cdot\hat{\mathbf{e}}_z)^2\right)\nonumber\\
    &-J^{\text{IL}}\sum_{i}\mathbf{S}_i^{\rm bot}\cdot \mathbf{S}_i^{\rm top}-\sum_{i}\mathbf{D} \cdot (\mathbf{S}_i^{\rm top}\times \mathbf{S}_i^{\rm bot}),
\end{align}
where $\sum_{\langle i,j \rangle}$ sums over the nearest neighbors.
The system size is $30\times60\times2$ spins, and each layer is modeled by a two-dimensional triangular lattice. The 
spins are coupled 
through a nearest-neighbor intralayer exchange interaction of $J^{\rm IF}=\SI{20}{meV}$ in both layers. Spins directly on top of each other in the two layers interact via an
 IEC $J^{\rm IL}$
and an IL-DMI $\mathbf{D}$. 
The easy-axis anisotropy is set to $K_x^{\rm top}=\SI{0.5}{\micro eV}$ and $K_z^ {\rm bot}=\SI{3}{\micro eV}$ for the top and bottom layers, respectively. Additionally, the top layer has a hard-axis or easy-plane anisotropy of $K_z^{\rm top}=-\SI{10}{\micro eV}$,
modeling the dipolar-induced shape anisotropy. During the simulations, the Landau-Lifshitz-Gilbert equation~\cite{gilbert2004phenomenological} is integrated with the Heun method and a time step of $\Delta t=\SI{10}{fs}$. 
Initially, the spins are relaxed for $t_{0}=$\SI{20}{ns} being saturated in the direction of the external field of $B_z=$\SI{80}{mT} or $B_x=$\SI{20}{mT} for the bottom layer PMOKE and top layer LMOKE simulations, respectively. For the PMOKE simulations, then the out-of-plane field is swept from $B=$\SI{80}{mT} to $B=$\SI{-80}{mT} in steps of $\Delta B=$\SI{0.5}{mT}, and back. During the sweep the top layer is magnetized in the $+x$ direction. For LMOKE, the in-plane field ranges from $B=\SI{20}{mT}$ to $B=\SI{-20}{mT}$ with the same step $\Delta B=$\SI{0.5}{mT}, where the bottom layer is magnetized in the $-z$ direction. At each field the simulation runs for $t_{1}=$\SI{10}{ns} for both field orientations. The temperature is set to $T=\SI{20}{mK}$ and the Gilbert damping to $\alpha=1$. 
The rather high damping value was chosen such that equilibrium is reached at each field step during the simulation despite the much shorter time scale of the simulation compared to the experiments, resulting in smooth hysteresis curves.

\bibliographystyle{unsrt}
\bibliography{references}
\end{document}